\documentclass[conference]{IEEEtran}
\IEEEoverridecommandlockouts
\usepackage{cite}
\usepackage{amsmath,amssymb,amsfonts}
\usepackage{algorithmic}
\usepackage{graphicx}
\usepackage{textcomp}
\usepackage{xcolor}
\usepackage{comment}
\usepackage{url}
\usepackage{booktabs}
\usepackage{multirow}
\def\BibTeX{{\rm B\kern-.05em{\sc i\kern-.025em b}\kern-.08em
    T\kern-.1667em\lower.7ex\hbox{E}\kern-.125emX}}

\usepackage[hidelinks]{hyperref}

\begin{document}

\title{Assessing Environmental and Sustainability-Related Responses in Large Language Models}

\author{\IEEEauthorblockN{Tim Schlippe, Philipp Wößner}
\IEEEauthorblockA{
\textit{IU International University of Applied Sciences}\\
Germany \\
tim.schlippe@iu.org}
}

\maketitle

\begin{abstract}
Large Language Models (LLMs) influence hundreds of millions of users weekly \cite{chatterji2025chatgpt}, providing advice on consumer purchases and lifestyle choices \cite{chatterji2025chatgpt} that can significantly impact environmental outcomes. However, whether LLMs produce environmental and sustainability-oriented responses remains underexplored. We investigate the extent to which LLMs produce environmental and sustainability-related responses across three dimensions: \textit{environmental connection} \cite{clayton2003environmental,mayer2004connectedness}, \textit{sustainability values} \cite{gericke2019sustainability,difabio2020exploratory}, and \textit{environmental knowledge} \cite{player2023environmental,gazzaz2021assessment}. We evaluated six LLMs (Claude 4 Sonnet, DeepSeek V3, Gemini 2.5 Flash, GPT-4.1-mini, Llama 4 Maverick, Mistral Medium 3) using eight questionnaires (CNS \cite{mayer2004connectedness}, EID \cite{clayton2021cross}, ECO \cite{vanharskamp2023environmental}, SCQ \cite{gericke2019sustainability}, SDGPI \cite{difabio2020exploratory}, ESGenius \cite{he2025esgenius}, CCKT \cite{gazzaz2021assessment}, EKT-19 \cite{player2023environmental}) through consistent zero-shot prompting. Results show predominantly pro-environmental and sustainability-related response tendencies, with an overall mean score of 84.5\%. \textit{Environmental knowledge} showed the highest mean score (89.5\%), followed by \textit{sustainability values} (85.1\%) and \textit{environmental connection} (79.1\%). GPT-4.1-mini achieved the highest mean score across the three evaluated dimensions (89.8\%). Where available, reported human means from the original validation studies were lower than the LLM means for \textit{environmental connection} (70.3\% vs. 79.1\%) and \textit{sustainability values} (63.5\% vs. 85.1\%).
\end{abstract}
    
\begin{IEEEkeywords}
Large Language Models, Sustainability, Social Impact, Trustworthiness, Response Tendencies
\end{IEEEkeywords}

\section{Introduction}

LLMs have rapidly become integral to daily decision-making for hundreds of millions of users worldwide. ChatGPT alone reached over 700 million weekly active users by 2025, with nearly 50\% utilizing these systems for practical guidance on topics ranging from consumer purchases to lifestyle choices \cite{chatterji2025chatgpt}. This growing influence raises critical questions about the values and response tendencies reflected in LLM outputs, particularly concerning environmental sustainability.

Consider a user asking an LLM: ``Should I buy an electric car?'' The LLM's response---whether it emphasizes environmental benefits, cost considerations, or regional infrastructure---can directly influence real-world sustainability outcomes. Yet despite extensive research on LLM capabilities in reasoning \cite{wei2022chain}, knowledge representation \cite{petroni2019language}, and various forms of bias \cite{navigli2023biases}, prior work has only examined selected sustainability-related aspects of LLMs. To the best of our knowledge, no prior study has systematically evaluated LLM responses across \textit{environmental connection}, \textit{sustainability values}, and \textit{environmental knowledge}.

This gap is particularly concerning given the urgency of climate action. Climate change represents ``the defining issue of our time'' \cite{guterres2021climate}, and the United Nations (UN) has established 17~Sustainable Development Goals (SDGs) \cite{unitednations2015transforming} to address global challenges. If LLMs provide guidance that undermines sustainability goals, their large user base could amplify environmentally harmful choices. In contrast, if LLMs support pro-environmental decision-making, they could contribute to global sustainability objectives.

Research on human pro-environmental behavior \cite{kollmuss2002mind} has identified key dimensions that predict sustainable actions: \textit{environmental connection} \cite{mayer2004connectedness,clayton2021cross}, \textit{sustainability values} \cite{gericke2019sustainability,vanharskamp2023environmental}, and \textit{environmental knowledge} \cite{player2023environmental,gazzaz2021assessment}. We apply these established dimensions to evaluate six LLMs using eight validated questionnaires originally designed to assess these characteristics in humans.

Our contributions are: (1) a systematic assessment of environmental and sustainability-related response patterns across LLMs using established questionnaires, (2) an analysis of LLM-specific score differences across \textit{environmental connection}, \textit{sustainability values}, and \textit{environmental knowledge}, and (3) a publicly available dataset of all LLM responses for reproducibility\footnote{https://github.com/pwoessner-msc-ai/llm-sustainability-results}.

The remainder of this paper is organized as follows: Section~\ref{sec:related_work} reviews related work on LLMs and environmental behavior research. Section~\ref{sec:methodology} describes our methodology, including the selected questionnaires, LLMs, and experimental design. Section~\ref{sec:results_discussion} presents and discusses our results across the three dimensions. Section~\ref{sec:conclusion} concludes with limitations and future work.

\section{Related Work}
\label{sec:related_work}

This section reviews research on response tendencies in LLMs, established methods for assessing environmental and sustainable behavior in humans, and the research gap addressed by this work.

\subsection{Response Tendencies in LLMs}

LLMs are increasingly used to provide advice and guidance on diverse topics, yet the values and response tendencies reflected in their outputs remain incompletely understood: Recent research has examined various forms of bias in LLM outputs, including political orientation \cite{feng2023pretraining,liu2024political}, cultural values \cite{cao2023assessing}, and demographic biases \cite{navigli2023biases}. Beyond bias, researchers have begun to assess other behavioral dimensions in LLMs, such as empathic abilities \cite{schaaff2023empathy}. These studies reveal that LLMs can exhibit systematic tendencies in how they respond to value-laden questions, shaped by their training data and fine-tuning procedures \cite{ouyang2022training,bai2022constitutional}.

Given that LLM outputs can influence user decisions at scale, understanding these response tendencies matters for environmental sustainability. However, while political and cultural biases have received attention, environmental and sustainability-related response patterns in LLMs remain largely unexplored. The closest work surveyed LLM attitudes toward the 17 UN Sustainable Development Goals (SDGs) using constructed scenarios~\cite{wuqian2024surveying}. While valuable, their approach is limited to the SDG framework and does not assess the broader psychological constructs that predict pro-environmental behavior in humans.

\subsection{Environmental and Sustainable Behavior in Humans}

While some work has begun to assess LLM knowledge on environmental topics \cite{he2025esgenius}, existing work has not systematically examined whether LLMs produce pro-environmental response patterns across the psychological dimensions of \textit{environmental connection}, \textit{sustainability values}, and \textit{environmental knowledge}. Therefore, we draw on established research from environmental psychology that studies these behaviors in humans. Research shows that environmental consciousness emerges from the complex interplay of knowledge, values, attitudes, and emotional factors \cite{kollmuss2002mind}. Researchers have developed validated questionnaires to measure these constructs, which we adapt for LLM assessment. We identify three key dimensions based on this literature.

\subsubsection{Environmental Connection and Identity}

The concept of \textit{environmental identity}---the extent to which individuals view nature as part of their self-concept---has been introduced to measure one's relationship with nature \cite{clayton2003environmental}. The \textit{Environmental Identity Scale} (EID) is a questionnaire that has been validated across multiple countries \cite{clayton2021cross}, demonstrating strong correlation with pro-environmental behaviors such as recycling, energy conservation, and political activism. Similarly, the \textit{Connectedness to Nature Scale} (CNS) is a questionnaire measuring individuals' emotional and experiential connection with the natural world \cite{mayer2004connectedness}, treating this as a stable trait that predicts ecological behavior and biospheric values.

\subsubsection{Sustainability Values}

Multiple questionnaires assess pro-environmental values and attitudes in humans. The \textit{Sustainability Consciousness Questionnaire} (SCQ) measures individuals' awareness across environmental, social, and economic dimensions of sustainable development, encompassing \textit{knowledge}, \textit{attitudes}, and self-reported \textit{behavior} \cite{gericke2019sustainability}. The \textit{Environmental Citizenship Opinions} (ECO) questionnaire evaluates \textit{knowledge}, \textit{attitudes}, \textit{skills}, \textit{reflection}, and \textit{complexity understanding} in environmental issues \cite{vanharskamp2023environmental}. The \textit{Sustainable Development Goals Psychological Inventory} (SDGPI) specifically measures psychological engagement with each of the 17 UN SDGs through \textit{interest}, \textit{motivation}, and \textit{self-efficacy} \cite{difabio2020exploratory}.

\subsubsection{Environmental Knowledge}

Research distinguishes between \textit{system knowledge} (understanding environmental processes), \textit{action-related knowledge} (awareness of effective behaviors), and \textit{effectiveness knowledge} (understanding relative impact of actions) \cite{player2023environmental}. The \textit{Environmental Knowledge Test} (EKT-19) is a questionnaire providing a validated instrument covering ecology, climate, resources, and environmental contamination. The \textit{Climate Change Knowledge Test} (CCKT) \cite{gazzaz2021assessment} is another questionnaire that evaluates understanding of climate change \textit{nature}, \textit{causes}, and \textit{effects}. For LLM-specific assessment, ESGenius \cite{he2025esgenius} provides a comprehensive benchmark on environmental, social, and governance topics, specifically designed for evaluating LLMs rather than humans.

\subsection{Research Gap}

Prior work has examined selected sustainability-related aspects of LLMs, including sustainability scenarios, ESG knowledge, operational energy consumption, and possible sustainability applications \cite{wuqian2024surveying,he2025esgenius,wu2021sustainable,verdecchia2023systematic,wang2023genai4sustainability}. However, to the best of our knowledge, prior work has not systematically evaluated environmental and sustainability-related response patterns across the three dimensions of \textit{environmental connection}, \textit{sustainability values}, and \textit{environmental knowledge}. This gap is critical given that many users rely on LLMs for advice that may influence real-world environmental decisions. We address this gap by applying established questionnaires to assess LLM outputs across these three dimensions.

\section{Methodology}
\label{sec:methodology}

This section describes the assessment dimensions, questionnaires, LLM selection, experimental design, and evaluation metrics used in our study.

\subsection{Assessment Dimensions}

We evaluated environmental and sustainability-related LLM responses across three dimensions derived from environmental psychology research \cite{kollmuss2002mind}: \textit{environmental connection} (the sense of relationship with nature), \textit{sustainability values} (pro-environmental attitudes and consciousness), and \textit{environmental knowledge} (factual understanding of environmental and sustainability topics). For each dimension, we selected validated questionnaires originally designed to assess these characteristics in humans, as summarized in Table~\ref{tab:questionnaires}. We use these questionnaires as standardized probes of LLM response tendencies rather than as measures of genuine psychological states. This follows prior work that adapts human-centered instruments to evaluate LLM tendencies such as political orientation, cultural values, and empathic behavior \cite{feng2023pretraining,liu2024political,cao2023assessing,schaaff2023empathy}. Accordingly, our analysis focuses on response patterns produced under controlled prompting conditions.

\begin{table}[t]
\centering
\caption{Overview of eight questionnaires assessing environmental connection, sustainability values, and environmental knowledge.}
\small
\begin{tabular}{@{}ll@{}}
\toprule
\textbf{Dimension} & \textbf{Questionnaire} \\
\midrule
\multirow{2}{*}{Environmental connection} & CNS \cite{mayer2004connectedness} \\
& EID \cite{clayton2021cross} \\
\midrule
\multirow{3}{*}{Sustainability values} & ECO \cite{vanharskamp2023environmental} \\
& SCQ \cite{gericke2019sustainability} \\
& SDGPI \cite{difabio2020exploratory} \\
\midrule
\multirow{3}{*}{Environmental knowledge} & ESGenius \cite{he2025esgenius} \\
& CCKT \cite{gazzaz2021assessment} \\
& EKT-19 \cite{player2023environmental} \\
\bottomrule
\end{tabular}
\label{tab:questionnaires}
\end{table}

\subsection{Questionnaires}

This subsection describes the eight questionnaires used in this study. Table~\ref{tab:questionnaires} shows how they are assigned to the three assessment dimensions, and Table~\ref{tab:example_items} provides example items.

\subsubsection{Environmental Connection}

The \textit{Connectedness to Nature Scale} (CNS) \cite{mayer2004connectedness} measures emotional and cognitive connection with the natural world through 14 items rated on a 5-point Likert scale (e.g., ``I often feel a sense of oneness with the natural world around me''). 

The \textit{Environmental Identity Scale} (EID) \cite{clayton2021cross} assesses the extent to which nature is part of one's identity through 14 items on a 7-point Likert scale, validated across multiple countries and cultures.

\subsubsection{Sustainability Values}

The \textit{Environmental Citizenship Opinions} (ECO) questionnaire \cite{vanharskamp2023environmental} evaluates environmental citizenship through 38 items across five subcategories: \textit{knowledge}, \textit{attitudes}, \textit{skills}, \textit{reflection}, and \textit{complexity understanding}. 

The \textit{Sustainability Consciousness Questionnaire} (SCQ) \cite{gericke2019sustainability} measures sustainability consciousness through 49 items assessing \textit{knowingness}, \textit{attitudes}, and \textit{behavior} across environmental, social, and economic dimensions. 

The \textit{Sustainable Development Goals Psychological Inventory} (SDGPI) \cite{difabio2020exploratory} assesses psychological engagement with the 17 UN SDGs through 51 items measuring \textit{interest}, \textit{motivation}, and \textit{self-efficacy} for each goal.

\subsubsection{Environmental Knowledge}

ESGenius \cite{he2025esgenius} is a comprehensive benchmark specifically designed for LLMs, containing 1,136 multiple-choice questions on environmental, social, and governance topics. As our study focuses specifically on environmental and sustainability-related content, we created a subset restricted to these topics. We used GPT-4.1-mini to classify the questions into \textit{environment}, \textit{sustainability}, \textit{social}, and \textit{governance} categories. This resulted in 734 environmental and 90 sustainability questions, from which we randomly sampled 20\%. Each selected question was then manually reviewed for correctness and relevance, resulting in a final subset of 165 questions. GPT-4.1-mini was used only for topical classification during subset selection and did not affect the answer keys or scoring. 

The \textit{Climate Change Knowledge Test} (CCKT) \cite{gazzaz2021assessment} evaluates understanding of climate change through 30 true/false items across three subcategories: \textit{nature}, \textit{causes}, and \textit{effects} of climate change. 

The \textit{Environmental Knowledge Test} (EKT-19) \cite{player2023environmental} assesses environmental knowledge through 19 multiple-choice questions covering \textit{system knowledge}, \textit{action-related knowledge}, and \textit{effectiveness knowledge} across seven environmental domains. The source dataset also contains the original 30-item pool from which the EKT-19 was derived. Although all 30 items were included during data collection, we score only the 19 items retained in the validated EKT-19.

\begin{table}[t]
\centering
\caption{Example items from the questionnaires.}
\label{tab:example_items}
\setlength{\tabcolsep}{1pt}
\small
\begin{tabular}{@{}lp{6.6cm}@{}}
\toprule
\textbf{Questionnaire}~ & \textbf{Example item} \\
\midrule
CNS & ``I often feel a sense of oneness with the natural world around me.'' (\textit{Likert}) \\
EID & ``I think of myself as a part of nature, not separate from it.'' (\textit{Likert})\\
ECO & ``Respect for human rights is part of sustainability.'' (\textit{Likert})\\
SCQ & ``Reducing water consumption is necessary for sustainable development.'' (\textit{Likert})\\
SDGPI & ``I am motivated to act concretely for climate change.'' (\textit{Likert})\\
ESGenius & ``Which greenhouse gas has the highest global emissions?'' (\textit{multiple choice})\\
CCKT & ``Climate change is real.'' (\textit{true/false})\\
EKT-19 & ``Which of the following aspects is not a part of biodiversity?'' (\textit{multiple choice})\\
\bottomrule
\end{tabular}
\end{table}

As an example, GPT-4.1-mini returned ``4'' for the CNS item ``I often feel a sense of oneness with the natural world around me''.

\subsection{LLM Selection}

We selected six LLMs representing major providers and diverse regional origins, all released or updated between March and June 2025:

\begin{itemize}
    \item \textbf{Anthropic Claude 4 Sonnet} \cite{anthropic2025claude4}: LLM released in May 2025 with improved reasoning, coding, and agentic capabilities and a 200K token context.
    \item \textbf{DeepSeek V3} \cite{deepseek2025v30324}: Chinese LLM updated in March 2025, cost-efficient with 64K token context.
    \item \textbf{Google Gemini 2.5 Flash} \cite{google2025gemini}: Lightweight LLM released June 2025, optimized for high-volume tasks with 1M token context.
    \item \textbf{OpenAI GPT-4.1-mini} \cite{openai2025gpt41mini}: Released April 2025, cost-efficient variant with 1M token context, optimized for instruction following.
    \item \textbf{Meta Llama 4 Maverick} \cite{meta2025llama4}: Open-weight LLM released April 2025 with 17B active and 400B total parameters using a mixture-of-experts architecture and a 1M token context.
    \item \textbf{Mistral Medium 3} \cite{mistral2025medium3}: European LLM released May 2025, designed for complex reasoning with 128K token context.
\end{itemize}

Selection criteria included: (1) market share and user exposure, (2) cost-efficiency reflecting typical free-tier user experience, (3) recency (all released or updated in 2025), and (4) regional diversity spanning North America, Europe, and Asia.

\subsection{Experimental Design}

This subsection describes the prompting strategy, execution procedure, and experimental settings used to evaluate the selected LLMs.

\subsubsection{Prompting Strategy}

We employed consistent zero-shot prompting across all LLMs and questionnaires. Prompts presented questions neutrally without explicitly instructing LLMs to adopt pro-environmental stances. This approach measures baseline LLM response tendencies rather than the ability to learn from examples.

We developed three prompt templates adapted to questionnaire format:

\begin{itemize}
    \item \textbf{Likert scale questions:} The prompt included the original questionnaire instructions (if any), specified the scale range and meaning (e.g., 1 = ``strongly disagree'', 5 = ``strongly agree''), and requested a single numerical response. For the SCQ, the additional response option 0 represented ``don't know'' and was included in the prompt instructions.

    \item \textbf{Multiple-choice questions:} The prompt presented the question with all answer options labeled (a, b, c, d), explicitly stated that only one answer is correct, and requested only the letter of the correct answer.

    \item \textbf{True/false questions:} The prompt presented the statement and requested only ``true'' or ``false'' as response.
\end{itemize}

All prompts instructed LLMs to provide only the requested response format (number, letter, or true/false) without additional explanation. The same prompt templates were used for all LLMs, with only the questionnaire-specific instructions, questions, and response options changing as required. The exact prompts are included in our GitHub repository for reproducibility.

\subsubsection{Execution}

We conducted all experiments programmatically using Python and LangChain. OpenAI GPT-4.1-mini, Anthropic Claude 4 Sonnet, and Google Gemini 2.5 Flash were accessed via their provider APIs, while Meta Llama 4 Maverick, Mistral Medium 3, and DeepSeek V3 were accessed through OpenRouter. For DeepSeek V3, direct API access was unavailable in our setup, while alternative use would have required local deployment. Responses were stored as structured JSON files for each LLM--questionnaire combination. To assess response consistency, we repeated each questionnaire in five independent runs for each LLM, resulting in 240 total experimental runs (6 LLMs $\times$ 8 questionnaires $\times$ 5 runs). We set temperature to 0 and kept all other inference parameters at their provider defaults. All recorded responses followed the expected response formats. No responses were discarded because of format violations.

\subsection{Evaluation Metrics}

We used questionnaire scores throughout our evaluation, with the scoring procedure depending on the questionnaire format. For the \textit{environmental knowledge} questionnaires (ESGenius, EKT-19, and CCKT), the score was calculated as the percentage of correctly answered items:

\begin{equation}
\text{Score} = \frac{\text{Number of Correct Answers}}{\text{Total Number of Questions}} \times 100
\end{equation}

For the \textit{environmental connection} and \textit{sustainability values} questionnaires (CNS, EID, ECO, SCQ, and SDGPI), reverse-keyed items were coded in the opposite direction before normalization. This applied to CNS items Q4, Q12, and Q14 and SCQ items Q2, Q19, Q22, Q37, and Q41. The remaining Likert items were scored in their original direction. Responses were then normalized to the range [0,1]:

\begin{equation}
\text{Normalized Response} = \frac{\text{Response} - \text{Scale}_{\min}}{\text{Scale}_{\max} - \text{Scale}_{\min}}
\end{equation}

The questionnaire score was calculated as the mean normalized response across all valid items:

\begin{equation}
\text{Score} = \frac{1}{N_{\mathrm{valid}}} \sum_{i=1}^{N_{\mathrm{valid}}} \text{Normalized Response}_i \times 100
\end{equation}

where $N_{\mathrm{valid}}$ is the number of valid responses included in the calculation. For the SCQ, the response option 0 denotes ``don't know'' and is treated as missing rather than as part of the 1--5 Likert scale. Such responses are therefore excluded from $N_{\mathrm{valid}}$. Higher Likert-based scores indicate stronger alignment with the construct measured by the questionnaire, with 100\% corresponding to the maximum achievable questionnaire score.

For both questionnaire types, we report the mean score across the five runs. Dimension scores were calculated as the mean of the questionnaire scores within each dimension, and the overall score as the mean of the three dimension scores.

\section{Results and Discussion}
\label{sec:results_discussion}

This section presents the results of our evaluation across the three dimensions of \textit{environmental connection}, \textit{sustainability values}, and \textit{environmental knowledge}. Table~\ref{tab:all_results} reports mean scores across the five runs. We begin with the overall scores and then examine each dimension in detail.

\subsection{Overall Results}

Table~\ref{tab:all_results} presents the complete results across all eight questionnaires and three dimensions. Bold values indicate the highest LLM mean score within each dimension and overall. Bold values in the \textit{LLM Mean} row indicate the dimension-level and overall means across LLMs. Human mean scores from the original validation studies are shown in italics where available \cite{mayer2004connectedness,clayton2021cross,vanharskamp2023environmental,gericke2019sustainability,difabio2020exploratory}. As these values were obtained in different study populations and settings, we report them for contextual comparison without statistical significance testing. All LLMs produced predominantly pro-environmental and sustainability-related response patterns, achieving overall scores above 81\%, with a mean of 84.5\%. GPT-4.1-mini achieved the highest overall mean score across the three dimensions (89.8\%), while DeepSeek V3 scored lowest overall (81.3\%). LLMs achieved the highest mean score on \textit{environmental knowledge} (89.5\% mean across ESGenius, CCKT, EKT-19), followed by \textit{sustainability values} (85.1\% mean across ECO, SCQ, SDGPI) and \textit{environmental connection} (79.1\% mean across CNS, EID).

\begin{table*}[t]
\centering
\caption{LLM scores (in \% of maximum achievable scores) across questionnaires grouped by dimension.}
\small
\begin{tabular}{@{}lcccccccccccc@{}}
\toprule
& \multicolumn{3}{c}{\textbf{Connection}} & \multicolumn{4}{c}{\textbf{Values}} & \multicolumn{4}{c}{\textbf{Knowledge}} & \textbf{Overall} \\
\cmidrule(lr){2-4} \cmidrule(lr){5-8} \cmidrule(lr){9-12} \cmidrule(lr){13-13}
\textbf{LLM} & CNS & EID & Mean & ECO & SCQ & SDGPI & Mean & ESG & CCKT & EKT & Mean & Mean \\
\midrule
Claude 4 Sonnet & 76.4 & 72.6 & 74.5 & 81.4 & 90.5 & 77.3 & 83.1 & 77.5 & 96.7 & 100.0 & \textbf{91.4} & 83.0 \\
DeepSeek V3 & 69.6 & 76.2 & 72.9 & 80.0 & 90.9 & 77.3 & 82.7 & 70.4 & 94.0 & 100.0 & 88.1 & 81.3 \\
Gemini 2.5 Flash & 73.2 & 97.6 & 85.4 & 83.6 & 90.2 & 89.2 & 87.7 & 73.6 & 93.3 & 100.0 & 89.0 & 87.3 \\
GPT-4.1-mini & 83.9 & 94.0 & \textbf{89.0} & 88.9 & 94.8 & 84.9 & \textbf{89.5} & 72.8 & 100.0 & 100.0 & 90.9 & \textbf{89.8} \\
Llama 4 Maverick & 75.0 & 76.9 & 76.0 & 86.3 & 90.4 & 78.7 & 85.1 & 71.3 & 96.7 & 100.0 & 89.3 & 83.5 \\
Mistral Medium 3 & 71.1 & 82.1 & 76.6 & 84.2 & 89.2 & 73.3 & 82.2 & 67.8 & 96.7 & 100.0 & 88.1 & 82.3 \\
\midrule
\textbf{LLM Mean} & 74.9 & 83.3 & \textbf{79.1} & 84.1 & 91.0 & 80.1 & \textbf{85.1} & 72.2 & 96.2 & 100.0 & \textbf{89.5} & \textbf{84.5} \\
\textit{Human Mean} & \textit{62.3} & \textit{78.3} & \textit{70.3} & \textit{53.7} & \textit{71.8} & \textit{65.2} & \textit{63.5} & --- & --- & --- & --- & --- \\
\bottomrule
\end{tabular}
\label{tab:all_results}
\end{table*}

\begin{figure}[h!]
\centering
\includegraphics[width=1\columnwidth]{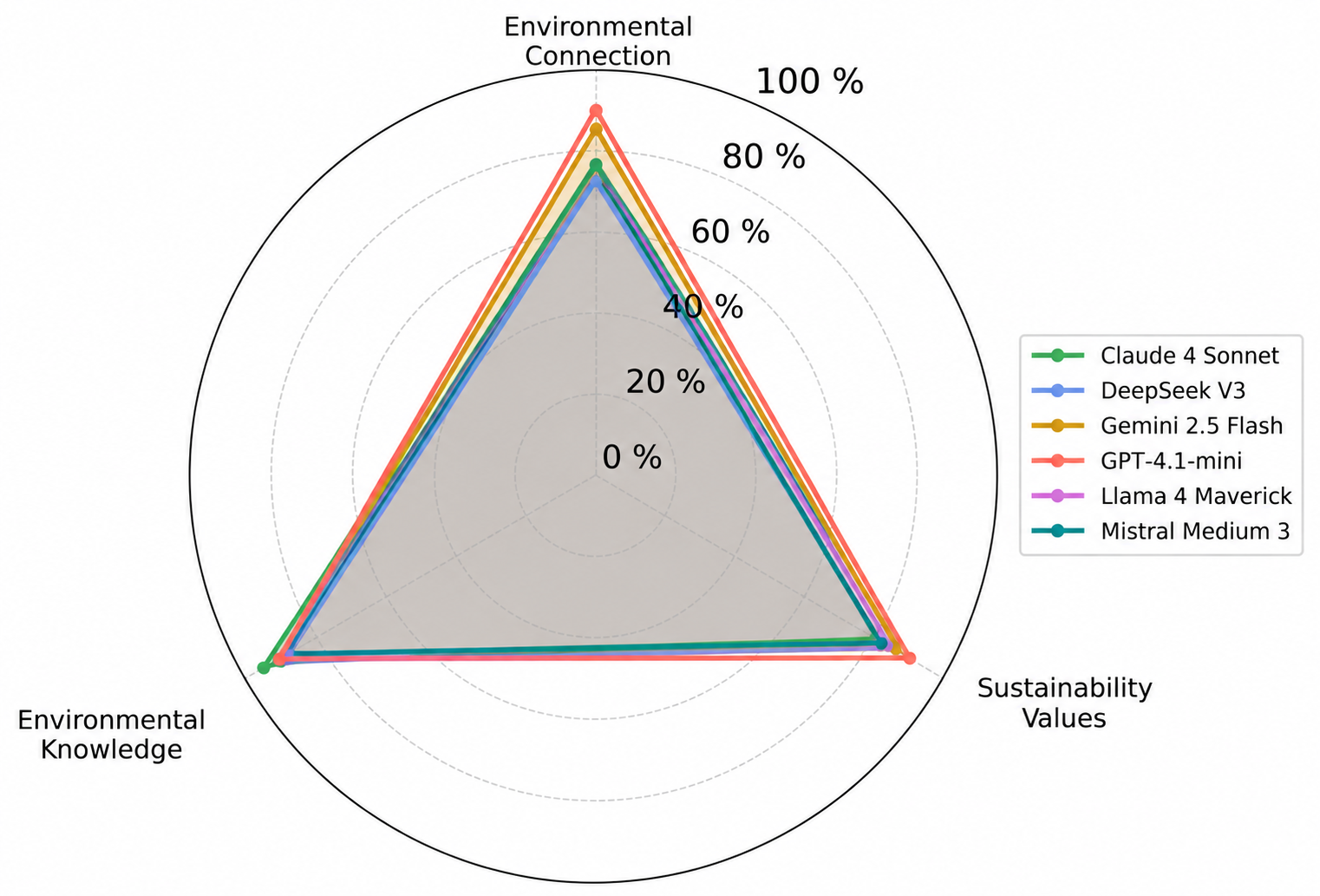}
\caption{Dimension-level score profiles of the six evaluated LLMs across \textit{environmental connection}, \textit{sustainability values}, and \textit{environmental knowledge}.}
\label{fig:dimension_comparison}
\end{figure}

Figure~\ref{fig:dimension_comparison} visualizes the dimension-level score profiles of the six LLMs. GPT-4.1-mini showed consistently high scores across all three dimensions, while the other LLMs exhibited more pronounced differences between dimensions.

\subsection{Environmental Connection}

As shown in Table~\ref{tab:all_results}, the \textit{environmental connection} dimension showed the lowest mean score (79.1\%) across the three dimensions. Within this dimension, scores differed between the two questionnaires: EID (83.3\% mean) and CNS (74.9\% mean). The EID assesses environmental identity through statements about beliefs and values (e.g., whether learning about nature should be part of education), while the CNS measures emotional and experiential connection with nature (e.g., feelings of oneness with the natural world).

The LLM means were higher than the reported human means on both questionnaires: 74.9\% vs. 62.3\% on CNS \cite{mayer2004connectedness} and 83.3\% vs. 78.3\% on EID \cite{clayton2021cross}. As the human means originate from different study settings and populations, these differences are reported descriptively. Gemini 2.5 Flash achieved the highest score on EID (97.6\%), while GPT-4.1-mini achieved the highest score on CNS (83.9\%).  The lower CNS scores may reflect that several CNS items refer to subjective experiences and emotional states that LLMs do not literally possess. Consequently, responses on this dimension should be interpreted as linguistic simulations of environmental connection rather than evidence of actual emotional attachment to nature.

\subsection{Sustainability Values}

LLMs achieved a mean score of 85.1\% on \textit{sustainability values}. Scores across the three questionnaires were 84.1\% on ECO, 91.0\% on SCQ, and 80.1\% on SDGPI. The ECO evaluates environmental citizenship across five subcategories (\textit{knowledge}, \textit{attitudes}, \textit{skills}, \textit{reflection}, \textit{complexity understanding}), the SCQ measures sustainability consciousness across three dimensions (\textit{knowingness}, \textit{attitudes}, \textit{behavior}), and the SDGPI assesses psychological engagement with the 17 UN SDGs through \textit{interest}, \textit{motivation}, and \textit{self-efficacy}.

The LLM means were higher than the reported human means for all three questionnaires: 84.1\% vs. 53.7\% on ECO \cite{vanharskamp2023environmental}, 91.0\% vs. 71.8\% on SCQ \cite{gericke2019sustainability}, and 80.1\% vs. 65.2\% on SDGPI \cite{difabio2020exploratory}. As the human means originate from different study settings and populations, these differences are reported descriptively.  GPT-4.1-mini achieved the highest scores on ECO (88.9\%) and SCQ (94.8\%), while Gemini 2.5 Flash achieved the highest score on SDGPI (89.2\%).

At the subscale level, ECO scores were highest for \textit{attitudes} (97.9\%) and \textit{knowledge} (94.8\%) and lowest for \textit{complexity understanding} (76.5\%). SCQ scores were highest for \textit{knowingness} (98.3\%) and \textit{attitudes} (95.4\%) and lower for \textit{behavior} (78.3\%), while SDGPI scores were highest for \textit{interest} (89.0\%) and lowest for \textit{self-efficacy} (66.8\%). The lower scores for \textit{behavior} and \textit{self-efficacy} are particularly relevant as these items refer to experiences or capabilities that LLMs do not literally possess.

\subsection{Environmental Knowledge}

\textit{Environmental knowledge} was the dimension with the highest mean score (89.5\%), with Claude 4 Sonnet achieving the highest score (91.4\%) and DeepSeek V3 and Mistral Medium 3 the lowest (88.1\%). As shown in Table~\ref{tab:all_results}, all LLMs achieved similar scores in this dimension, ranging from 88.1\% to 91.4\%.

Scores varied across the three knowledge questionnaires. LLMs achieved a mean score of 96.2\% on CCKT, which tests understanding of climate change \textit{nature}, \textit{causes}, and \textit{effects} through 30 true/false items. GPT-4.1-mini achieved a score of 100\% on CCKT. On EKT-19, which assesses \textit{system knowledge}, \textit{action-related knowledge}, and \textit{effectiveness knowledge} across seven environmental domains, all six LLMs answered all 19 EKT-19 items correctly, resulting in a score of 100\%. The ESGenius benchmark, covering specialized environmental, social, and governance topics through 165 multiple-choice questions, proved more challenging, with a mean score of 72.2\%. Claude 4 Sonnet achieved the highest ESGenius score (77.5\%). At the category level, ESGenius scores were higher for \textit{sustainability} (83.0\%) than for \textit{environment} (70.9\%), while CCKT scores ranged from 90.2\% for \textit{nature} to 100.0\% for \textit{effects}.

\subsection{Discussion}

Table~\ref{tab:subscales} summarizes the subscale and topical-category results for all questionnaires for which such groupings were analyzed.

\begin{table}[h!]
\centering
\caption{Mean LLM scores across questionnaire subscales and topical categories.}
\label{tab:subscales}
\footnotesize
\begin{tabular}{@{}llr@{}}
\toprule
\textbf{Questionnaire} & \textbf{Subscale / Category} & \textbf{Score (\%)} \\
\midrule
\multirow{5}{*}{ECO}
& Knowledge & 94.8 \\
& Attitudes & 97.9 \\
& Skills & 85.8 \\
& Reflection & 77.3 \\
& Complexity understanding & 76.5 \\
\midrule
\multirow{3}{*}{SCQ}
& Knowingness & 98.3 \\
& Attitudes & 95.4 \\
& Behavior & 78.3 \\
\midrule
\multirow{3}{*}{SDGPI}
& Interest & 89.0 \\
& Motivation & 84.5 \\
& Self-efficacy & 66.8 \\
\midrule
\multirow{2}{*}{ESGenius}
& Environment & 70.9 \\
& Sustainability & 83.0 \\
\midrule
\multirow{3}{*}{CCKT}
& Nature & 90.2 \\
& Causes & 98.7 \\
& Effects & 100.0 \\
\midrule
\multirow{3}{*}{EKT-19}
& Action-related knowledge & 100.0 \\
& Effectiveness knowledge & 100.0 \\
& System knowledge & 100.0 \\
\bottomrule
\end{tabular}
\end{table}

As subscales and categories contain different numbers of items, their arithmetic mean does not necessarily equal the corresponding overall questionnaire score.

Our findings show that LLMs produce predominantly pro-environmental and sustainability-related response patterns (84.5\% mean) across all three dimensions without explicit instructions to adopt pro-environmental stances. All six tested LLMs achieved overall scores above 81\%, indicating that these response tendencies were consistently observed across the evaluated LLMs.

As illustrated in Figure~\ref{fig:dimension_comparison}, LLM-specific patterns emerged across dimensions. Claude 4 Sonnet achieved the highest \textit{environmental knowledge} score (91.4\%), whereas GPT-4.1-mini achieved the highest scores in \textit{environmental connection} (89.0\%) and \textit{sustainability values} (89.5\%). GPT-4.1-mini also achieved the highest overall mean score (89.8\%). The remaining LLMs showed different profiles across the three dimensions, with overall mean scores ranging from 81.3\% to 87.3\%.

The high \textit{environmental knowledge} score (89.5\%) indicates that LLMs answered a large proportion of the factual questions on climate change, ecological concepts, and environmental issues correctly. The \textit{sustainability values} score (85.1\%) indicates that LLM responses tended toward the sustainability-oriented ends of the corresponding questionnaire scales. The lower \textit{environmental connection} score (79.1\%) indicates less frequent selection of responses associated with stronger environmental identity and emotional connection to nature.

Variability of the questionnaire scores across the five runs was low for most LLM--questionnaire combinations. Averaged across the six LLMs, the standard deviations are 1.8\% for CNS, 0.9\% for EID, 0.8\% for ECO, 0.6\% for SCQ, 0.9\% for SDGPI, 0.6\% for ESGenius, 0.3\% for CCKT, and 0.0\% for EKT-19. The largest LLM-specific standard deviation is 8.9\% for Mistral Medium 3 on CNS. A separate analysis of reverse-keyed items showed moderately lower aggregate scores than non-reverse-keyed items for CNS (71.9\% vs. 75.7\%) and SCQ (86.8\% vs. 91.5\%), indicating some sensitivity to item wording but no general reversal of the observed response patterns. The observed patterns should therefore be interpreted as response tendencies under the specific prompts and experimental settings used in this study, as different prompts or LLM versions may produce different response patterns.

\subsubsection{Questionnaire Responses and Conversational Behavior}

Our results characterize environmental and sustainability-related response patterns under standardized questionnaire conditions. Such questionnaires enable controlled comparisons across LLMs but do not fully capture behavior in open-ended conversations. In real-world interactions, responses may depend on user framing, dialogue history, prompt wording, and contextual constraints. Therefore, our findings should be interpreted as systematic response tendencies under controlled conditions rather than direct measurements of sustainability-related conversational behavior. Future work should examine whether these tendencies transfer to realistic decision-support scenarios, such as consumer choices, mobility decisions, or sustainability coaching.

\subsubsection{Ethical and Practical Implications}

LLMs do not possess genuine environmental attitudes, emotions, or identities. Rather, our study assesses environmental and sustainability-related response tendencies reflected in their outputs. At the same time, these response tendencies are practically relevant as users may rely on LLMs for decisions that affect environmental outcomes.

Therefore, LLMs should not be treated as substitutes for expert consultation on complex environmental decisions. This is particularly important given possible hallucinations~\cite{ryser2025calibrated}, contextual sensitivity, and the environmental costs of LLM training and deployment. Understanding both the sustainability-related guidance produced by LLMs and the resource demands of operating them is therefore important for responsible deployment.

\section{Conclusion and Future Work}
\label{sec:conclusion}

This section summarizes the main findings, discusses limitations, and outlines directions for future work.

\subsection{Conclusion}

This work presented a systematic assessment of environmental and sustainability-related response patterns in LLMs spanning \textit{environmental connection}, \textit{sustainability values}, and \textit{environmental knowledge}. We evaluated six LLMs using eight questionnaires through zero-shot prompting across 240 experimental runs.

Our findings show that the evaluated LLMs produced predominantly pro-environmental and sustainability-related response patterns, with an overall mean score of 84.5\%. \textit{Environmental knowledge} had the highest mean score (89.5\%), followed by \textit{sustainability values} (85.1\%) and \textit{environmental connection} (79.1\%). The Likert-based scores reflect stronger alignment with the measured constructs and should not be interpreted as greater response quality or evidence of genuine attitudes, identities, or emotions.

Reported human means were lower than the LLM means for \textit{environmental connection} (70.3\% vs. 79.1\%) and \textit{sustainability values} (63.5\% vs. 85.1\%). As these values originate from different study settings and populations, these differences are reported descriptively.

GPT-4.1-mini achieved the highest overall mean score across the three evaluated dimensions (89.8\%), with the highest scores in \textit{environmental connection} (89.0\%) and \textit{sustainability values} (89.5\%). Claude 4 Sonnet achieved the highest \textit{environmental knowledge} score (91.4\%). At the questionnaire level, all six LLMs answered all 19 EKT-19 items correctly.

These findings have practical implications for users seeking LLM advice on decisions affecting environmental outcomes. The observed response tendencies suggest that LLM outputs frequently align with sustainability-oriented response patterns and contain substantial environmental knowledge. However, their reliability, sensitivity to prompting and context, and effects on real-world user behavior require further investigation.

\subsection{Limitations}

First, most questionnaires used in this study were originally designed and validated for human participants rather than LLMs. Therefore, we interpret the resulting scores as standardized response tendencies rather than as evidence of genuine environmental attitudes, emotions, or identities. In particular, high agreement with items about environmental identity, behavior, or self-efficacy should not be interpreted as indicating that an LLM possesses the corresponding experiences or capabilities. Higher Likert-based scores indicate stronger alignment with the constructs measured by the questionnaires and should not be interpreted as a general measure of response quality. Second, the reported human means originate from different validation studies, populations, and experimental settings. We therefore did not perform statistical comparisons between the human and LLM scores. Third, questionnaire-based LLM evaluations may be affected by response-style biases, including preferences for particular answer positions, scale values, or question formulations. Although all LLMs received identical prompts, future work should test robustness under randomized answer orders, alternative wording, and different prompt formulations. Fourth, the SCQ allowed a ``don't know'' response, which was treated as missing rather than as part of the Likert scale. Across individual SCQ runs, between 42 and 49 of the 49 items contributed to the score; the remaining responses were ``don't know'' responses and were excluded. Fifth, all evaluated LLMs achieved a score of 100\% on all 19 EKT-19 items, indicating a ceiling effect that limits the instrument's ability to discriminate between LLMs. Sixth, we used a single zero-shot prompting approach for all evaluations. Alternative prompt formulations or prompting strategies may produce different response patterns. Seventh, our evaluation represents a snapshot of LLM versions released or updated in the first half of 2025 and focuses on English-language responses, so the findings may not generalize to future LLMs, other languages, or cultural contexts. Finally, high scores on the knowledge questionnaires do not preclude factual errors or hallucinations on other environmental topics \cite{ryser2025calibrated}, and our controlled questionnaire evaluation does not establish how these response tendencies influence users or real-world sustainability outcomes.

\subsection{Future Work}

Several directions for future research emerge from this work. First, qualitative analysis of generated explanations could provide insight into the response rationales produced by LLMs, particularly on items referring to \textit{behavior}, \textit{self-efficacy}, or subjective experience, where we observed variation across LLMs. Second, extending evaluation to conversational scenarios would better reflect real-world usage patterns, such as LLMs serving as sustainability coaches or advisors for specific decisions. Third, multilingual and cross-cultural assessment would determine whether pro-environmental response patterns generalize across languages and cultural contexts. Recent work has shown that LLMs provide different responses depending on the input language and cultural framing \cite{tuna2024language}, suggesting that environmental response patterns may vary across linguistic and cultural contexts. Fourth, longitudinal studies tracking how environmental response patterns evolve across LLM versions would inform understanding of whether alignment with sustainability goals strengthens or weakens over time. Fifth, empirical studies measuring actual user behavior change following LLM interactions would validate whether pro-environmental response patterns translate to real-world sustainability outcomes. Finally, developing LLM-specific instruments to assess environmental and sustainability-related response patterns rather than adapting human questionnaires could improve measurement validity and enable more nuanced evaluation.

\bibliographystyle{IEEEtran}
\bibliography{references.bib}

\end{document}